\pdfoutput=1
\documentclass[acmsmall,screen,nonacm]{acmart}

\usepackage{latexsym}
\usepackage{mathrsfs}
\usepackage{multirow}
\usepackage{amsmath}

\usepackage{amssymb}
\usepackage{amsfonts}
\usepackage{tabularx}
\usepackage[boxed,ruled,lined]{algorithm2e}
\usepackage{algorithmic}
\usepackage{bm}
\usepackage[inline]{enumitem}
\usepackage{acronym}

\newcommand{\eg}{\emph{e.g., }}

\acrodef{IR}{information retrieval}

\usepackage{amsmath,amsfonts,bm}

\def\eqref#1{equation~\ref{#1}}

\def\1{\bm{1}}

\DeclareMathAlphabet{\mathsfit}{\encodingdefault}{\sfdefault}{m}{sl}
\SetMathAlphabet{\mathsfit}{bold}{\encodingdefault}{\sfdefault}{bx}{n}

\author{Zhipeng Yi}
\affiliation{%
  \institution{University of Science and Technology of China}
  \city{Hefei}
  \country{China}
}
\email{zhipengyi@mail.ustc.edu.cn}

\author{Ruizi Wang}
\affiliation{%
  \institution{University of Science and Technology of China}
  \city{Hefei}
  \country{China}
}
\email{wangrz_ustc@mail.ustc.edu.cn}

\author{Chen Xu}
\orcid{0000-0002-3070-9358}
\affiliation{%
  \institution{Renmin University of China}
  \city{Beijing}
  \country{China}
}
\email{xc_chen@ruc.edu.cn}

\author{Chuyuan Wang}
\affiliation{%
  \institution{Kuaishou Technology}
  \city{Beijing}
  \country{China}
}
\email{wangchuyuan@kuaishou.com}

\author{Xiaoshuang Chen}
\affiliation{%
  \institution{Kuaishou Technology}
  \city{Beijing}
  \country{China}
}
\email{chenxiaoshuang@kuaishou.com}

\author{Kaiqiao Zhan}
\affiliation{%
  \institution{Kuaishou Technology}
  \city{Beijing}
  \country{China}
}
\email{zhankaiqiao@kuaishou.com}

\author{Yongqi Liu}
\affiliation{%
  \institution{Kuaishou Technology}
  \city{Beijing}
  \country{China}
}
\email{liuyongqi@kuaishou.com}

\author{Wenjie Wang}
\affiliation{%
  \institution{University of Science and Technology of China}
  \city{Hefei}
  \country{China}
}
\email{wenjiewang96@gmail.com}

\renewcommand{\shortauthors}{Yi et al.}

\acmJournal{TOIS}
\acmVolume{0}
\acmNumber{0}
\acmArticle{0}
\acmMonth{1}
\acmYear{2026}
\copyrightyear{2026}
\acmDOI{XXXXXXX.XXXXXXX}
\setcopyright{acmlicensed}



\newcommand{\aff}[1]{\textsuperscript{\normalfont #1}}
\newcommand{\arxivabstract}{}
\newcommand{\setarxivabstract}[1]{\renewcommand{\arxivabstract}{#1}}

\newcommand{\makearxivtitle}{%
  \thispagestyle{empty}%
  \begin{center}
    \vspace*{-3em}
    {\sffamily\bfseries\fontsize{17.5}{22.5}\selectfont
      HabitSim: Habit-Aware LLMs for\\[1pt]
      User Simulation in Short-Video Recommendation\par}
    \vspace{1.3em}
    {\fontsize{11.5}{17}\selectfont
      Zhipeng Yi\aff{1,$\ast$}\quad
      Ruizi Wang\aff{1,$\ast$}\quad
      Chen Xu\aff{2}\quad
      Chuyuan Wang\aff{3}\\
      Xiaoshuang Chen\aff{3}\quad
      Kaiqiao Zhan\aff{3}\quad
      Yongqi Liu\aff{3}\quad
      Wenjie Wang\aff{1,\dag}\par}
    \vspace{0.8em}
    {\small
      \aff{1}University of Science and Technology of China, Hefei, China\\
      \aff{2}Renmin University of China, Beijing, China\qquad
      \aff{3}Kuaishou Technology, Beijing, China\par}
    \vspace{0.55em}
    {\footnotesize\ttfamily
      \{zhipengyi, wangrz\_ustc\}@mail.ustc.edu.cn,\;
      xc\_chen@ruc.edu.cn,\;
      wenjiewang96@gmail.com\\
      \{wangchuyuan, chenxiaoshuang, zhankaiqiao, liuyongqi\}@kuaishou.com\par}
    \vspace{0.45em}
    {\footnotesize $^{\ast}$Equal contribution.\quad $^{\dag}$Corresponding author.\par}
  \end{center}
  \vspace{0.6em}
  {\centering\color{black!55}\rule{0.86\textwidth}{0.4pt}\par}
  \vspace{0.7em}
  \begin{center}
    {\sffamily\bfseries\large Abstract\par}
  \end{center}
  \vspace{-0.2em}
  \begingroup
    \leftskip=2.2em \rightskip=2.2em
    \small\setlength{\parindent}{1em}\noindent
    \arxivabstract\par
    \vspace{0.7em}\noindent
    \textbf{Keywords:} User simulation, Habit theory, Short-video recommendation\par
  \endgroup
  \vspace{0.5em}
  {\centering\color{black!55}\rule{0.86\textwidth}{0.4pt}\par}
  \vspace{0.8em}
}

\fancypagestyle{arxivpagestyle}{%
  \fancyhf{}%
  \fancyhead[L]{\small\sffamily HabitSim: Habit-Aware LLMs for User Simulation in Short-Video Recommendation}%
  \fancyhead[R]{\small\sffamily\thepage}%
}
\AtBeginDocument{\pagestyle{arxivpagestyle}}

\title[HabitSim: Habit-Aware LLMs for User Simulation in Short-Video Recommendation]{HabitSim: Habit-Aware LLMs for User Simulation in Short-Video Recommendation}

\begin{document}

\setarxivabstract{%
The emergence of Large Language Models (LLMs) has made user simulation a promising paradigm for evaluating recommendation strategies without costly online experiments. Short-video recommendation poses unique challenges for user simulation because users watch continuous sequences of videos within each visit while exhibiting persistent consumption patterns across sessions. Existing LLM-based simulators typically rely on prompting or token-level fine-tuning to model item-level or single-session responses, leaving cross-session behavioral consistency unmodeled in the training objective. Through an empirical analysis of longitudinal short-video logs, we observe substantial cross-session persistence in user consumption intensity.

Grounded in economic habit-formation theory, where past consumption accumulates into a habit stock that shapes current utility, we propose HabitSim, a habit-aware LLM user simulator for short-video recommendation. HabitSim scores each session by averaging gratification across videos and penalizing the squared gap between the session's mean consumption intensity and a reference level derived from earlier sessions. A multi-task denoising module estimates a smoothed engagement target from click and completion feedback. We fit population-level and personalized rewards to this target and combine their scores according to each user's held-out fit and history length. Initialized via supervised fine-tuning, HabitSim optimizes session-level watch-time trajectories using Group Relative Policy Optimization (GRPO). Extensive experiments on two real-world datasets demonstrate that HabitSim consistently outperforms traditional watch-time predictors and representative LLM-based simulators across video-level, session-level, and distributional metrics, while providing informative signals for downstream policy analysis and cold-start recommendation.
}
\renewcommand{\shortauthors}{Yi et al.}
\hypersetup{pdfauthor={Zhipeng Yi, Ruizi Wang, Chen Xu, Chuyuan Wang, Xiaoshuang Chen, Kaiqiao Zhan, Yongqi Liu, Wenjie Wang},pdftitle={HabitSim: Habit-Aware LLMs for User Simulation in Short-Video Recommendation}}
\makearxivtitle

\section{Introduction}

With the rise of large language models (LLMs), LLM-based simulators can use their language understanding and reasoning abilities to generate user actions that resemble real behavior~\cite{Temporal-Aware,RecUserSim,Generative-Agents-in-Recommendation}.
Such techniques have attracted growing attention in recommender systems (RS) because they enable testing and iteration of recommendation strategies without reliance on expensive real-user experiments~\cite{RecSim,Hsu_2024}. 
Short-video platforms make this especially important and challenging, since users watch many videos per visit, and their interests can change quickly during continuous scrolling.

\begin{figure}[t]
    \centering
    \includegraphics[width=\linewidth]{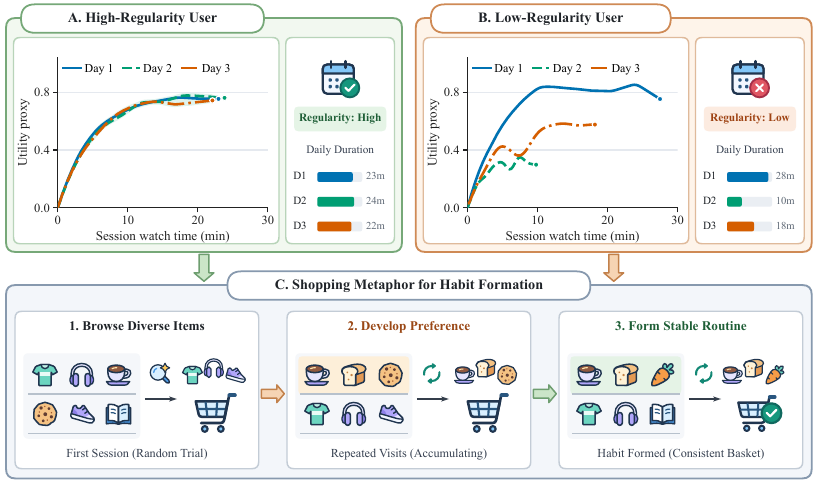}
    \Description{Three-panel motivation diagram for HabitSim. Panel A (High-Regularity User) plots three daily utility-versus-watch-time curves (Day 1, Day 2, Day 3) exhibiting a consistent daily peak alongside a HIGH habit indicator and aligned daily watch bars. Panel B (Low-Regularity User) plots three daily utility-versus-watch-time curves exhibiting irregular peaks and noisy spikes alongside a LOW habit indicator and uneven daily watch bars. Panel C (Shopping Metaphor for Habit Formation) depicts a three-step progression from (1) browsing diverse items in a first session (random trial), through (2) developing item preference over repeated visits, to (3) forming a stable routine with a consistent habitual basket.}
    \caption{Temporal consumption patterns and conceptual motivation for \textbf{HabitSim}. (\textbf{A})--(\textbf{B}) Three-day engagement utility patterns across watch time for a high-regularity user versus a low-regularity user. (\textbf{C}) A market-basket metaphor illustrating how repeated consumption gradually evolves from initial exploration into a stable routine.}
    \label{fig:Figure1}
    \vspace{-0.2cm}
\end{figure}

To adapt LLMs for recommendation scenarios, existing research commonly follows two paradigms for user simulation in RS. The first is the prompt-based method, which utilizes zero-shot or few-shot learning to guide the LLM without parameter updates. These methods synthesize user profiles, historical interactions, and behavioral patterns into structured prompts to elicit representative responses~\cite{Generative-Agents-in-Recommendation,Zhu2024CSHI,RecSim}. The second is the post-training method, which involves fine-tuning the LLM on domain-specific interaction data. For instance, UserMirrorer~\cite{Mirror} distills raw recommendation feedback into preference-labeled pairs, employing Supervised Fine-Tuning (SFT) to align the simulator's outputs with actual user behaviors in recommendation tasks.

However, existing paradigms largely optimize isolated item decisions or token-level step predictions~\cite{RecSim}. Even when historical interactions are supplied in the input context, standard prompting and teacher-forced fine-tuning lack a sequence-level objective that enforces consistency between a generated session and the user's long-term consumption baseline, making multi-step rollouts prone to cumulative drift. In short-video recommendation, capturing such inter-session continuity is essential for modeling the longitudinal evolution of user engagement. In the following, we present empirical motivation for modeling these cross-session dynamics.

As illustrated in Figures~\ref{fig:Figure1}(A) and (B), longitudinal interaction logs from real-world short-video feeds~\cite{THU} characterize the temporal consumption patterns of distinct users over a three-day window, where the horizontal axis tracks watch time across daily sessions and the vertical axis reflects an engagement utility proxy derived from click and completion signals. For regular users such as Figure~\ref{fig:Figure1}(A), daily consumption curves exhibit consistent concave shapes and peak intensities across days, indicating that consecutive sessions are temporally coupled rather than independent events (detailed population-level evidence is provided in Section~\ref{sec:motivation_exp}).

Drawing on economic habit-formation theory~\cite{pollak1970habit,habit,becker1988rational}, we formalize this cross-session dependence through a habit stock $H_s$ summarizing past consumption. As illustrated in Figure~\ref{fig:Figure1}(C), much as a consumer visiting a market repeatedly progresses from exploratory browsing to a stable purchasing basket anchored in prior visits, a viewer accustomed to watching short videos for an extended period after dinner tends to maintain a comparable consumption intensity in subsequent sessions. We model diminishing marginal returns within each video and average the resulting gratification scores over the session. A quadratic penalty then measures how far the session's mean consumption intensity departs from the historical reference level.

Instantiating habit-aware utility modeling on real-world short-video logs entails two primary challenges reflected in Figures~\ref{fig:Figure1}(A) and (B): (1) \textit{noisy implicit feedback}, where raw click and completion signals are perturbed by incidental factors such as accidental taps or external interruptions~\cite{denoising}, which can distort utility estimation if not smoothed; and (2) \textit{behavioral heterogeneity under data sparsity}, where cross-session regularity varies substantially across individuals—the user in Figure~\ref{fig:Figure1}(A) follows a stable daily routine whereas the user in Figure~\ref{fig:Figure1}(B) is far more erratic—making a single global reward overly rigid for habitual users and purely personalized fitting unstable for sparse or irregular histories.

To address these challenges, we propose HabitSim, a habit-aware LLM user simulation framework for short-video recommendation. The session return combines mean per-video gratification with a single habit term, so a longer video sequence does not automatically give gratification more weight. First, we introduce a multi-task denoising module to estimate smoothed click and completion expectations, providing a low-variance target for fitting the structured utility parameters. Second, we fit both a population reward model and a regularized model for each user. We blend their scores using the fit on held-out sessions and the amount of available history. Finally, starting from a Supervised Fine-Tuning (SFT) warm-up policy, HabitSim optimizes session trajectory generation through Group Relative Policy Optimization (GRPO) guided by the hybrid habit-aware reward.

Overall, our contributions are threefold:
\begin{enumerate}[label=(\arabic*),leftmargin=*,nosep]
    \item We introduce an economic habit-formation perspective to short-video user simulation, modeling intra-session diminishing returns and cross-session behavioral persistence within a unified session-level reward formulation.
    
    \item We propose HabitSim, an LLM-based watch-time simulator that integrates multi-task feedback denoising and reliability-weighted hybrid reward estimation into an SFT-initialized GRPO post-training pipeline.
    
    \item Extensive experiments on two real-world datasets demonstrate that HabitSim consistently outperforms traditional watch-time models and LLM-based simulators across video-level, session-level, and distributional metrics, while supporting downstream diversity analysis and cold-start policy learning.
\end{enumerate}

\noindent%
To facilitate reproducibility of our work, we share our code at \url{https://anonymous.4open.science/r/HabitSim-78F7/}.

\section{Related Work}
\label{sec:related}

\subsection{User Simulation for Recommender Systems}
\label{sec:rw_simulation}

User simulation has long been used to approximate user--system interaction in a controllable and
reproducible manner. An early and influential family models examination and click behavior under
ranked lists: position-bias and cascade models assume that users inspect items sequentially and
make stopping decisions conditioned on what they have already examined~\cite{cascade,browsing}.
Later work argued that user satisfaction is better explained by multi-step interaction
trajectories than by isolated clicks, and simulated search trails, whole sessions, and
conversational turns to obtain more faithful estimates of user utility and system
effectiveness~\cite{WhiteHuang2010,Baskaya2012,SunZang2018CRS,Zou2020QRec,ZhangBalog2020,Afzali2023UserSimCRS}.
A complementary line packages such response models into configurable simulation platforms so that
policies can be compared without live traffic~\cite{RecSim,Hsu_2024,Jagerman2019Nonstationary}.
Writing every behavioral assumption down as a parametric response function makes the resulting
estimates interpretable, but it also bounds what the simulator can express. In many such
implementations, no state accumulates between sessions.

Large language models made open-ended, human-like responses attainable without an explicit
response function. One group of methods keeps the LLM frozen and invests in the prompt and the
surrounding scaffolding: prompted LLMs can approximate human preference judgments on
conversational recommendation under certain
conditions~\cite{Wang2023iEvalLM,Thomas2024SIGIRSearcherPreferences}, generative-agent designs
synthesize profiles and histories into structured prompts and let the agent act autonomously in a
recommendation environment~\cite{Generative-Agents-in-Recommendation,RecUserSim}, memory-augmented
architectures let a simulated user refer back to what it previously did~\cite{recagent},
controllability-oriented designs add human-in-the-loop
mechanisms~\cite{Zhu2024CSHI}, and further work equips agents with planning or tool
use~\cite{shi2024Planner,Zhao2024ToolRec}. Since no training is required, these simulators adapt
quickly to new domains, but behavior depends on prompt phrasing and all behavioral evidence must
fit into a finite context window, where models use information unevenly depending on where it
appears~\cite{lost,llm}; recent evaluations question how faithfully prompted agents reproduce
multi-turn human behavior~\cite{lu2025llm}.

A second group adapts the model's parameters using logged interactions. UserMirrorer distills raw
feedback into preference-labeled pairs and applies supervised fine-tuning followed by direct
preference optimization~\cite{Mirror,rafailov2023direct}; other work fine-tunes LLMs to act as
user simulators~\cite{zhang2025llm}, conditions simulated behavior on personality
constructs~\cite{ma2025pub}, injects temporal information so that trajectories respect sequential
order~\cite{Temporal-Aware}, or maintains an explicit user profile~\cite{bang2025llm}. Fidelity
improves over prompting because the adaptation signal comes from real logs, yet two properties of
this literature bear on our work. The learning target is usually the next response or the current
session in isolation, so a session is treated as an independent prediction problem even when
consecutive sessions belong to the same user. And where a reward or preference signal is used, it
often comes directly from observed feedback rather than from a model of why the user behaves that way
over time, so temporal information can be available to the model without any part of the
objective rewarding temporal consistency. Our optimization stage uses the same machinery as this
line of work, adopting group relative policy optimization~\cite{grpo}, which replaces the learned
value network with a baseline estimated from a group of sampled trajectories, together with
parameter-efficient adaptation~\cite{hu2022lora} and an established training
framework~\cite{sheng2025hybridflow}. Our distinction is the explicit origin of the reward: rather
than using only an observed preference or correctness signal, we derive it from a theory-informed
habit-stock model of consumption and fit it at both population and user levels.

\begin{table}[t]
  \centering
  \small
  \setlength{\tabcolsep}{4pt}
  \caption{Positioning of HabitSim with respect to representative user simulators and watch-time
  models. ``Cross-session'' distinguishes methods that receive cross-session information as input
  from those whose \emph{objective} rewards cross-session consistency.}
  \label{tab:related}
  \resizebox{\linewidth}{!}{%
  \begin{tabular}{llllll}
  \toprule
  Method & Target & How obtained & Feedback & Cross-session & Personalization \\
  \midrule
  Click models~\cite{cascade,browsing}              & Item    & Hand-specified & N/A      & N/A       & N/A \\
  RecSim~\cite{RecSim}                              & Session & Hand-specified & N/A      & N/A       & Configured \\
  CRS simulators~\cite{ZhangBalog2020,Afzali2023UserSimCRS} & Session & Hand-specified & N/A  & N/A       & Persona \\
  TPM / D2Q / CREAD~\cite{tpm,zhan2022deconfounding,cread} & Item & Supervised     & Debiased & N/A     & Features \\
  Agent4Rec~\cite{Generative-Agents-in-Recommendation} & Session & Prompting    & Raw      & N/A       & Profile \\
  RecAgent~\cite{recagent}                          & Session & Prompting      & Raw      & Memory (input) & Profile \\
  CSHI~\cite{Zhu2024CSHI}                           & Session & Prompting      & Raw      & N/A       & Profile \\
  DyTa4Rec~\cite{Temporal-Aware}                    & Session & Post-training  & Raw      & Temporal features (input) & Global \\
  UserMirrorer~\cite{Mirror}                        & Response & SFT + DPO     & Raw pairs & N/A      & Global \\
  \textbf{HabitSim (ours)}                          & Session & SFT + GRPO     & Denoised & \textbf{Habit reward (objective)} & Reliability-weighted \\
  \bottomrule
  \end{tabular}%
  }
\end{table}

Table~\ref{tab:related} places representative simulators on these dimensions. Cross-session
structure is either absent or, where present, supplied as input in the form of longer histories or
temporal features rather than encoded in the training objective. In the cited methods, approaches
that post-train on feedback consume it in raw form, while methods that explicitly address feedback
noise are primarily rankers rather than simulators.

\subsection{Engagement Signals in Short-Video Recommendation}
\label{sec:rw_signals}

Short-video consumption produces dense continuous feedback rather than sparse binary labels, which
has made watch time the dominant optimization target. Tree-based progressive regression decomposes
the prediction into coarse-to-fine decisions~\cite{tpm}; classification--restoration frameworks
discretize watch time and reconstruct a continuous value while controlling the resulting
error~\cite{cread}; quantile-based formulations model its uncertainty rather than only its
conditional mean~\cite{CQE}. Related work optimizes watch-time gain instead of raw watch
time~\cite{zheng2022dvr}, studies how watch-time feedback should be used as a learning
signal~\cite{zhang2023leveraging}, and analyzes completion ratio as an engagement
measure~\cite{lebreton2020study}, while classical regression and ordinal-regression
treatments~\cite{dielman2005least,correa1998statistical,winship1984regression} remain competitive
reference points and serve as baselines in our experiments.

Raw engagement signals are also systematically distorted. Watch time is confounded by video
duration, which motivates explicit deconfounding~\cite{zhan2022deconfounding}, and observed watch
time mixes genuine interest with incidental behavior, motivating methods that recover interest
from biased and noisy signals~\cite{zhao2023uncovering}; more generally, implicit feedback contains
false-positive interactions that harm training unless they are down-weighted~\cite{denoising}.
Architecturally, multi-task formulations model the click-through and conversion stages jointly over
the entire exposure space~\cite{ESMM}, and factorization-based encoders remain standard backbones
for sparse predictive tasks~\cite{NFM,Cheng2016WideDeep,DeepFM}. We draw on both sub-literatures
for a different purpose. These methods aim at an accurate point estimate of engagement for one
video, which is the right objective inside a ranker; in our setting the estimate is an intermediate
quantity used to fit a session-level history-dependent parameter. The parameter is obtained by
regressing an engagement proxy over a user's history, so noise in the dependent variable propagates
directly into the fitted parameter, a concern that does not arise when the prediction itself is the
deliverable.

\subsection{Cross-Session Dynamics and Habit Formation}
\label{sec:rw_habit}

Studies of session-based and sequential recommendation have repeatedly found that a session is not an
independent unit: group-level behavioral patterns across sessions improve robustness and
generalization~\cite{GNMSR}, sessions are often driven by several coexisting
intents~\cite{MultiIntentSIGIR2024}, finer-grained sequential modeling yields better preference
estimates~\cite{FineRecSIGIR2024}, and segment-level modeling captures interests that shift within
a single short video~\cite{he2025}, with large-scale behavior--content datasets making such
analyses possible at realistic scale~\cite{THU,gao2022kuairec}. The dependence is encoded in
learned representations, which supports prediction but does not by itself provide an interpretable
quantity describing cross-session regularity.

Economics and psychology offer complementary perspectives on longitudinal behavioral regularity. Economic
habit-formation models represent history dependence through an accumulated habit stock that enters current
utility or demand functions~\cite{pollak1970habit,habit,becker1988rational}, capturing persistent consumption
intensity and intertemporal complementarity across periods. Psychological accounts examine context-cued
automaticity in recurring environments~\cite{wood2007habits}, while empirical studies of short-video platforms
document habitual engagement~\cite{tiktok_addiction_frontiers_2022,li2025research} and binge-scrolling
patterns~\cite{binge_scrolling_2024} from a descriptive standpoint. Following the economic utility tradition,
HabitSim parameterizes cross-session dependence at the level of session consumption intensity via a structured
habit-stock reward, and employs it to post-train an LLM user simulator. Multi-task engagement denoising is
performed prior to parameter regression to prevent feedback variance from distorting the fitted coefficients,
while reliability-weighted personalization balances user-specific regularities against population-level stability.

\section{Preliminaries}
\label{sec:formulation}

We first formalize the user simulation task in short-video recommendation and then summarize the habit theory underlying HabitSim.

\subsection{Simulation in short-video recommendation}
We define the short-video recommendation task as follows. Let $\mathcal{U}$ denote the set of users and $\mathcal{I}$ denote the set of videos. When a user $u\in \mathcal{U}$ arrives at the system, they start a continuous session $s \in \mathcal{S}_u$ for watching videos (\eg one hour).

During each session $s$, the user interacts with a sequence of individual videos $i \in \mathcal{I}$. Formally, a session $s$ consists of a sequence of videos watched consecutively:
\[
I_{s} = [ i_1, i_2, \cdots, i_{n_s} ], ~i_k\in \mathcal{I}, 
\]
where $n_s$ is the number of videos consumed in session $s$. 

For each item, the short-video platform records engagement metrics $m_i$, including continuous watch time $t_i \in m_i$ and discrete implicit feedback signals, such as a binary click indicator $c_i \in m_i$. Let $M_s = [m_i\mid i\in I_s]$ denote the behavior trajectory in session $s$.

Then, the LLM-based user simulator $f$ aims to generate a session trajectory $\hat{M}_s$ conditioned on the user's historical trajectories $H_{<s} = [M_1, M_2, \ldots, M_{s-1}]$ and the sequence of videos $I_s$:
\[
\hat{M}_s = f(H_{<s}, I_s).
\]

In continuous-scrolling short-video feeds, watch time serves as the primary continuous indicator of user engagement; accordingly, we focus on generating session-level watch-time trajectories, while leveraging logged click and completion signals offline during reward estimation.

\subsection{Habit theory in economics}

Economic habit-formation theory models intertemporal behavioral persistence by allowing a consumer's current utility to depend not only on present consumption, but also on an accumulated \textit{habit stock} summarizing historical consumption levels~\cite{pollak1970habit,habit,becker1988rational}. Under this framework, repeated past consumption establishes an internal reference level that shapes engagement decisions in subsequent periods.

Formally, for session $s$, let $C_{s,t}$ denote the transformed consumption intensity at video step $t$, and let
\[
    \bar{C}_s=\frac{1}{n_s}\sum_{t=1}^{n_s}C_{s,t}
\]
denote the average consumption intensity within session $s$. We summarize the full history $H_{<s}$ by a scalar habit stock $H_s$ that evolves via exponential smoothing,
\begin{equation}
    H_s=\lambda H_{s-1}+(1-\lambda)\bar{C}_{s-1},
    \label{eq:habit_stock}
\end{equation}
where $\lambda \in [0,1]$ is the memory retention coefficient governing the relative weight of long-term history versus recent consumption.

Given the inherited stock $H_s$, the cross-session reference-gap signal is defined as
\[
    g_s=\bar{C}_s-\theta H_s,
\]
where $\theta \in \mathbb{R}$ governs how past consumption shifts the current reference level. Following quadratic habit-formation specifications in consumption economics~\cite{becker1988rational,alessie1997consumption}, we wrap the reference gap in a concave quadratic shaping function $\phi(g_s) = -g_s^2$, yielding the finite-session utility objective:
\begin{equation}
    U_s=\frac{1}{n_s}\sum_{t=1}^{n_s}u(C_{s,t},S_{s,t})-\eta (\bar{C}_s-\theta H_s)^2,
    \label{eq:total_utility}
\end{equation}
where $S_{s,t}$ tracks consumption within the session and $\eta\geq 0$ controls the strength of the habit term. Both $\bar{C}_s$ and the historical intensities used to construct $H_s$ are session means. Averaging the per-video utilities in Eq.~(\ref{eq:total_utility}) places the two components on the same per-session basis. In particular, the coefficient of the reference-gap penalty stays fixed as the number of videos changes.

\subsection{Habit in short-video recommendation}\label{sec:habit_theory}
\label{habit_in_rec}
As illustrated in Figure~\ref{fig:Figure1}, user engagement across distinct sessions $s_i, s_j \in \mathcal{S}_u$ exhibits systematic temporal coupling, which we refer to as \textit{cross-session influence}. Economic habit-stock modeling provides a natural structural decomposition for this behavior in short-video feeds:
\begin{itemize}[leftmargin=*]
\item \textbf{Intra-session gratification.} The utility $u(C_{s,t},S_{s,t})$ captures the immediate satisfaction from a video and its dependence on earlier viewing within the same session.
\item \textbf{Cross-session habit influence.} The penalty $-\eta g_s^2$ links the current session mean $\bar C_s$ to the reference level $\theta H_s$ inherited from earlier sessions.
\end{itemize}

This decomposition casts session trajectory generation as a sequential decision problem governed by both immediate item gratification and cross-session behavioral regularity. Accordingly, we instantiate these two components as a structured reward model for reinforcement learning (RL) post-training of the LLM simulator.

\section{Our Method: HabitSim}

\begin{figure}[t]
  \centering\includegraphics[width=\linewidth]{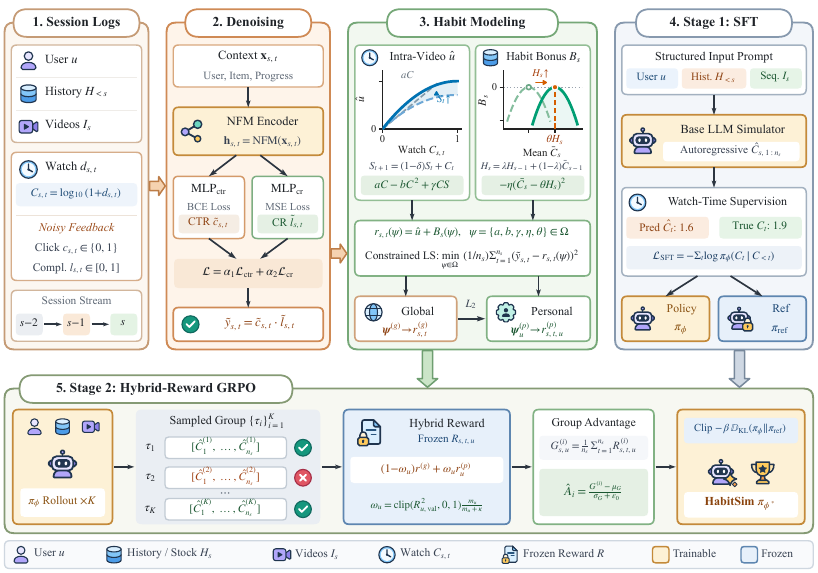}
  \Description{Five stages of HabitSim. A shared NFM encoder and two prediction heads turn logged click and completion data into a smoothed engagement target. Global and personalized models fit per-video scores that combine gratification with a shared session habit term. Supervised fine-tuning initializes the policy and its reference model. For each generated session, the policy receives the average of its hybrid video scores. GRPO compares these session returns within a group of candidate trajectories.}
  \caption{Training \textbf{HabitSim}. (\textbf{1})--(\textbf{2}) The denoising model estimates a smoothed target $\tilde{y}_{s,t}=\tilde{c}_{s,t}\tilde{l}_{s,t}$ from logged interactions. (\textbf{3}) Global and personalized models fit a score $r_{s,t}=\hat u(C_{s,t},S_{s,t})+B_s$ for each video. (\textbf{4}) Supervised fine-tuning initializes the policy and the frozen reference model. (\textbf{5}) For each of $K$ rollouts, averaging the hybrid scores over videos counts the habit term once. GRPO standardizes the resulting returns across rollouts.}
  \label{fig:framework}
\end{figure}

HabitSim generates a sequence of watch times for a user given prior sessions and the current list of videos. Figure~\ref{fig:framework} shows how we fit a habit-aware reward from logged feedback and use it to train the simulator.

\subsection{Habit modeling}
\label{subsec:habit}
In this section, we instantiate the habit-formation framework from Section~\ref{sec:habit_theory} as a structured surrogate reward for user simulation. By parameterizing intra-session gratification and cross-session habit influence with a compact set of economic coefficients, the reward captures diminishing marginal returns within each video while remaining data-efficient to fit on sparse per-user interaction histories.

\subsubsection{Habit-aware utility signal}
To represent user engagement across a session, we decompose the reward into an item-level gratification component and a session-level habit component.

For the \textbf{intra-session utility}, we adopt a quadratic specification with within-session accumulation to model the satisfaction derived from watching an individual video:
\begin{equation}
\label{ut}
    \hat{u}(C_{s,t}, S_{s,t}) = aC_{s,t} - bC_{s,t}^2 + \gamma C_{s,t}S_{s,t}, \quad C_{s,t} = \log_{10}(1 + d_{s,t}),
\end{equation}
where $d_{s,t}$ denotes the observed watch time at step $t$ of session $s$, and $C_{s,t}$ is the log-transformed consumption intensity. The state $S_{s,t}$ tracks accumulated consumption within the current session:
\[
S_{s,t+1} = (1 - \delta) S_{s,t} + C_{s,t},
\]
where $\delta\in[0,1]$ is the within-session decay rate. Holding $S_{s,t}$ fixed, the marginal utility of consumption is $a+\gamma S_{s,t}-2bC_{s,t}$. It decreases with $C_{s,t}$ when $b>0$. The interaction coefficient $\gamma$ determines how earlier viewing within the session changes this marginal utility.

For the \textbf{cross-session influence}, let
\begin{equation}
    \bar{C}_s=\frac{1}{n_s}\sum_{t=1}^{n_s}C_{s,t}, \qquad
    H_s=\lambda H_{s-1}+(1-\lambda)\bar{C}_{s-1}, \qquad
    g_s=\bar{C}_s-\theta H_s,
    \label{eq:hs}
\end{equation}
where $\bar{C}_s$ is the user's mean consumption intensity in session $s$, $H_s$ is the habit stock accumulated over prior sessions, and $g_s$ measures current session consumption relative to the history-anchored reference level $\theta H_s$.

\textbf{Length-normalized session return.}
Following quadratic habit-formation models~\cite{becker1988rational,alessie1997consumption}, we define the habit bonus as a nonpositive adjustment to gratification,
\begin{equation}
    B_s(\psi)=-\eta g_s^2=-\eta(\bar{C}_s-\theta H_s)^2.
    \label{eq:habit_bonus}
\end{equation}
Here $\psi=(a,b,\gamma,\eta,\theta)$ collects the utility parameters. Once a trajectory is complete, we compute $B_s(\psi)$ from its mean intensity and assign each video the score
\begin{equation}
    r_{s,t}(\psi)=\hat{u}(C_{s,t},S_{s,t})+B_s(\psi).
    \label{eq:reward}
\end{equation}
The score depends on the entire session through $B_s$. We average the scores over the $n_s$ videos to obtain the return
\begin{equation}
    G_s(\psi)=\frac{1}{n_s}\sum_{t=1}^{n_s}r_{s,t}(\psi)
    =\frac{1}{n_s}\sum_{t=1}^{n_s}\hat{u}(C_{s,t},S_{s,t})
    -\eta(\bar{C}_s-\theta H_s)^2.
    \label{eq:session_return}
\end{equation}
Since the same $B_s$ applies to every video, its average is exactly $B_s$. This recovers Eq.~(\ref{eq:total_utility}) with $u=\hat u$. The relative weight of the habit term does not change mechanically with session length, although the observed intensities and the states $S_{s,t}$ can still vary with length.

The quadratic form matters when comparing rollouts. All candidates for the same history share $H_s$, while each trajectory determines its own $\bar C_s$. With a linear adjustment $\eta(\bar C_s-\theta H_s)$, subtracting the group mean in GRPO would cancel the entire history-dependent term. The quadratic adjustment retains the interaction $2\eta\theta H_s\bar C_s$, so the relative scores of trajectories with different means can depend on past consumption.

\subsubsection{Parameter learning}
To estimate $\psi$ from logged interactions, we construct an engagement target from observed implicit feedback. For a video consumed at step $t$ of session $s$, the raw engagement signal is defined as
\[
y_{s,t} = c_{s,t} \cdot l_{s,t},
\]
where $c_{s,t} \in \{0,1\}$ is the binary click indicator and $l_{s,t} \in [0,1]$ is the video completion ratio (the watched fraction of the video's duration), reflecting the joint requirement of initiating and sustaining engagement.

Directly regressing on raw $y_{s,t}$ is sensitive to incidental interaction noise. We therefore first pass the raw signals through a multi-task denoising module (Section~\ref{sec:denoise}) to obtain a smoothed target $\tilde{y}_{s,t} = \tilde{c}_{s,t} \cdot \tilde{l}_{s,t}$, and estimate $\psi$ via constrained nonlinear least squares:
\begin{equation}
\label{eq:regression_loss}
\mathcal{L}_{\mathrm{reg}}(\psi) = \mathbb{E}_{\tau \sim \mathcal{D}} \left[ \frac{1}{n_s}\sum_{t=1}^{n_s} \left( \tilde{y}_{s,t} - r_{s,t}(\psi) \right)^2 \right], \qquad \psi\in\Omega,
\end{equation}
where $\Omega$ requires $b\geq0$ and $\eta\geq0$ and leaves $a$, $\gamma$, and $\theta$ unrestricted. These constraints imply concavity of $\hat u$ in $C_{s,t}$ for a fixed state and of $B_s$ in $\bar C_s$ for a fixed history. The state recursion couples successive videos, so these conditions alone do not imply joint concavity in the trajectory. The mixed partial of the habit term is $\partial^2 B_s/(\partial\bar C_s\,\partial H_s)=2\eta\theta$. For $\eta>0$, positive and negative $\theta$ correspond to intertemporal complementarity and satiation, respectively~\cite{becker1988rational}.

The per-video loss in Eq.~(\ref{eq:regression_loss}) also measures fit at the session level. Let $e_{s,t}=\tilde y_{s,t}-\hat u(C_{s,t},S_{s,t})$, and let $\bar e_s$ and $\bar{\tilde y}_s$ be the session means of $e_{s,t}$ and $\tilde y_{s,t}$. Decomposing the squared error gives
\[
 \frac{1}{n_s}\sum_{t=1}^{n_s}(\tilde y_{s,t}-r_{s,t}(\psi))^2
 =\frac{1}{n_s}\sum_{t=1}^{n_s}(e_{s,t}-\bar e_s)^2
   +(\bar{\tilde y}_s-G_s(\psi))^2.
\]
The shared habit term affects only the second component. This component also determines how we assess the reliability of personalized scores on held-out sessions.

\subsection{Denoising Module}
\label{sec:denoise}
In this section, we present the multi-task denoising module that maps the raw feedback product $y_{s,t}$ to a smoothed engagement target $\tilde{y}_{s,t}$.
Although watch time and completion are central engagement signals in short-video recommendation~\cite{zhang2023leveraging,zhao2023uncovering,zheng2022dvr}, individual observations are frequently perturbed by accidental taps, duration effects, and external interruptions~\cite{zhao2023uncovering,denoising}. Because our reward parameters are estimated on per-user histories that can contain relatively few sessions, high-variance outliers in raw feedback can disproportionately distort least-squares fitting. Estimating context-conditional expectations before regression provides a stabilized target for reward learning.

Specifically, we adopt a multi-task architecture that jointly predicts the context-conditional click probability $\tilde{c}_{s,t}\in[0,1]$ and expected completion ratio $\tilde{l}_{s,t}\in[0,1]$, forming the smoothed target as
\[
\tilde{y}_{s,t}=\tilde{c}_{s,t} \cdot \tilde{l}_{s,t}.
\]
The network is trained end-to-end with a weighted multi-task objective:
\begin{equation}
\label{eq:denoising}
\mathcal{L} = \alpha_1 \mathcal{L}_{\mathrm{ctr}} + \alpha_2 \mathcal{L}_{\mathrm{cr}},
\end{equation}
combining Binary Cross-Entropy (BCE) for click prediction with Mean Squared Error (MSE) for completion regression.

\subsubsection{CTR denoising.}
Raw binary clicks $c_{s,t}$ in continuous-scrolling feeds are susceptible to accidental touches during swiping.
Conditioning on user profile statistics (such as historical CTR and category affinity) alongside item attributes, we train the CTR head using BCE loss:
\[
    \mathcal{L}_{ctr} = - [c_{s,t} \log(\tilde{c}_{s,t}) + (1 - c_{s,t}) \log(1 - \tilde{c}_{s,t})],
\]
yielding a calibrated click probability $\tilde{c}_{s,t}$ that attenuates sporadic mis-taps.

\subsubsection{CR denoising.}
Brief interruptions can also affect observed completion ratios $l_{s,t}$.
We train the CR head with MSE loss while incorporating session-context features (such as session progress and recent scrolling depth):
\[
    \mathcal{L}_{cr} = (l_{s,t} - \tilde{l}_{s,t})^2,
\]
so that $\tilde{l}_{s,t}$ reflects the expected completion rate under the user's current viewing context.

\subsubsection{Joint learning.}
Following entire-space multi-task modeling~\cite{ESMM}, both prediction heads share a common representation encoder.
Specifically, we feed the user, item, and session feature vector $\mathbf{x}_{s,t}$ into a Neural Factorization Machine (NFM)~\cite{NFM} backbone to capture second-order and nonlinear feature interactions:
\[
\mathbf{h}_{s,t} = \mathrm{NFM}(\mathbf{x}_{s,t}).
\]

Two task-specific Multi-Layer Perceptron (MLP) towers then map $\mathbf{h}_{s,t}$ to the bounded predictions:
\begin{equation}
\tilde{c}_{s,t} = \sigma\big(\mathrm{MLP}_{\mathrm{ctr}}(\mathbf{h}_{s,t})\big), \qquad
\tilde{l}_{s,t} = \sigma\big(\mathrm{MLP}_{\mathrm{cr}}(\mathbf{h}_{s,t})\big),
\end{equation}
where $\sigma(\cdot)$ is the logistic sigmoid.
The resulting product $\tilde{y}_{s,t} = \tilde{c}_{s,t}\tilde{l}_{s,t}$ serves as a low-variance target for fitting the structured reward $r_{s,t}(\psi)$ in Eq.~(\ref{eq:regression_loss}), which subsequently guides GRPO post-training.

\subsection{Hybrid Reward-based GRPO}
\label{sec:hybrid_grpo}

With the structured reward model estimated offline, we optimize the LLM simulator via reinforcement learning using the session return in Eq.~(\ref{eq:session_return}) as the trajectory-level objective.

A central practical challenge is user heterogeneity under varying data availability: a single population-level reward overlooks distinct individual consumption routines, whereas purely user-specific fitting can be noisy for users with short interaction histories. To balance personalization and estimation stability, we introduce a Hybrid Reward-based GRPO scheme that interpolates between global and personalized rewards based on out-of-sample fitting reliability.

\subsubsection{Global Reward.}
We first fit $\boldsymbol{\psi}^{(g)}$ on the pooled training sessions using Eq.~(\ref{eq:regression_loss}). The global score for video $t$ is
\[
r_{s,t}^{(g)} = r_{s,t}(\boldsymbol{\psi}^{(g)}).
\]

\subsubsection{Personalized Reward.}
We fit a separate model on each user's training sessions $\mathcal{D}_{u,\mathrm{train}}$. With $L_2$ shrinkage toward the population parameters, the estimate is
\[
\boldsymbol{\psi}_u^{(p)}=\arg\min_{\psi\in\Omega}
\mathcal{L}_{\mathrm{reg}}(\psi;\mathcal{D}_{u,\mathrm{train}})
 +\rho_p\lVert\psi-\boldsymbol{\psi}^{(g)}\rVert_2^2,
\]
where $\rho_p>0$ controls the strength of shrinkage. The personalized score for each video is
\[
r_{s,t,u}^{(p)} = r_{s,t}(\boldsymbol{\psi}_u^{(p)}).
\]

\subsubsection{Hybrid Reward.}
For a user-specific weight $\omega_u\in[0,1]$, the hybrid score is
\[
R_{s,t,u} = (1-\omega_u)\,r_{s,t}^{(g)} + \omega_u\,r_{s,t,u}^{(p)}.
\]
To estimate $\omega_u$, we evaluate the personalized model on the logged trajectories in the user's held-out validation sessions $\mathcal V_u$. For each session we compare the mean score $G_s(\boldsymbol{\psi}_u^{(p)})$ in Eq.~(\ref{eq:session_return}) with the mean engagement target $\bar{\tilde y}_s$. We measure fit relative to the user's training-session mean using
\[
R^2_{u,\mathrm{val}}=1-
\frac{\sum_{s\in\mathcal{V}_u}\left(\bar{\tilde{y}}_s-G_s(\boldsymbol{\psi}_u^{(p)})\right)^2}
{\sum_{s\in\mathcal{V}_u}\left(\bar{\tilde{y}}_s-\bar{\tilde{y}}_{u,\mathrm{train}}\right)^2},
\qquad
\bar{\tilde{y}}_s=\frac{1}{n_s}\sum_{t=1}^{n_s}\tilde{y}_{s,t}.
\]
Here $\bar{\tilde{y}}_{u,\mathrm{train}}$ is the mean of the $m_u$ training-session averages. We discount the validation score for users with few training sessions,
\[
\omega_u=\operatorname{clip}(R^2_{u,\mathrm{val}},0,1)\frac{m_u}{m_u+\kappa},
\]
where $\kappa>0$. We set $\omega_u=0$ if there is insufficient history, no validation session, or a zero denominator. A personalized model that fails to improve on the training mean likewise receives zero weight.

\subsubsection{GRPO Post-training.}
We use Group Relative Policy Optimization (GRPO)~\cite{grpo} to compare $K$ trajectories $\{\tau_i\}_{i=1}^K$ sampled from the policy for the same history $H_{<s}$ and video sequence $I_s$. Each rollout uses its own generated watch times to compute the within-session states and mean intensity. The global and personalized models score the same trajectory using their respective parameters. We average the hybrid scores over videos to obtain the return for rollout $i$,
\begin{equation}
\label{eq:return}
G_{s,u}^{(i)} = \frac{1}{n_s}\sum_{t=1}^{n_s} R_{s,t,u}^{(i)}.
\end{equation}
Because $\omega_u$ is fixed across videos, this equals the same weighted combination of the two session returns in Eq.~(\ref{eq:session_return}). We then compare these $K$ returns within the group.

The policy parameters $\phi$ are updated by maximizing the clipped surrogate objective with KL regularization toward the SFT reference policy $\pi_{\text{ref}}$:
\begin{equation}
\label{eq:grpo_loss}
\mathcal{J}(\phi) = \mathbb{E}\left[ \frac{1}{K} \sum_{i=1}^K \min\!\big( \rho_i \hat{A}_i, \text{clip}(\rho_i, 1{-}\epsilon, 1{+}\epsilon) \hat{A}_i \big) - \beta \mathbb{D}_{\mathrm{KL}}[\pi_\phi \| \pi_{\text{ref}}] \right],
\end{equation}
where $\rho_i = \frac{\pi_\phi(\tau_i)}{\pi_{\phi_{\text{old}}}(\tau_i)}$ is the importance ratio and $\beta$ controls the KL penalty strength.

The group-relative advantage $\hat{A}_i$ is obtained by standardizing returns across the $K$ rollouts:
\[
\hat{A}_i = \frac{G_{s,u}^{(i)} - \text{Mean}(\{G_{s,u}^{(j)}\}_{j=1}^K)}{\text{Std}(\{G_{s,u}^{(j)}\}_{j=1}^K) + \epsilon_0},
\]
with numerical stability constant $\epsilon_0 > 0$.
The normalized session advantage $\hat{A}_i$ is assigned across all $n_s$ steps of trajectory $\tau_i$ ($\hat{A}_{i,t}=\hat{A}_i$), treating the complete session trajectory as the coherent behavioral unit of optimization.

Through reliability-weighted hybrid rewards and group-relative sequence optimization, HabitSim aligns generated trajectories with both population regularities and user-specific cross-session dynamics.

\begin{algorithm}[t]
    \caption{HabitSim Training Strategy}
    \label{alg:HabitSim}
\begin{minipage}{0.92\linewidth}
\begin{algorithmic}[1]
\REQUIRE Training logs $\mathcal D$, validation sessions $\{\mathcal V_u\}$, base policy $\pi_\phi$, denoising weights $\alpha_1,\alpha_2$, decay rates $\lambda,\delta$, shrinkage parameters $\rho_p,\kappa$, GRPO settings $K,\epsilon,\beta,\epsilon_0$
\ENSURE Trained simulator $\pi_{\phi^*}$
\STATE \textbf{Phase 1. Fit the reward models}
\STATE Train the denoising model with Eq.~(\ref{eq:denoising}) and set $\tilde y_{s,t}=\tilde c_{s,t}\tilde l_{s,t}$.
\STATE Fit $\boldsymbol{\psi}^{(g)}$ by minimizing Eq.~(\ref{eq:regression_loss}) on the training logs.
\FOR{$u\in\mathcal U$}
    \STATE Fit $\boldsymbol{\psi}^{(p)}_u$ with shrinkage toward $\boldsymbol{\psi}^{(g)}$.
    \STATE Compare $G_s(\boldsymbol{\psi}^{(p)}_u)$ with $\bar{\tilde y}_s$ on $\mathcal V_u$ and compute $\omega_u$ as in Section~\ref{sec:hybrid_grpo}.
\ENDFOR
\STATE \textbf{Phase 2. Train the simulator}
\STATE Minimize Eq.~(\ref{eq:sftloss}) and freeze a copy of the resulting policy as $\pi_{\mathrm{ref}}$.
\REPEAT
    \STATE Compute $H_s$ from $H_{<s}$ and sample $K$ trajectories from $\pi_\phi$ given $(H_{<s},I_s)$.
    \FOR{$i=1,\dots,K$}
        \STATE Compute the states and mean intensity of $\tau_i$ from its generated watch times.
        \STATE Score $\tau_i$ under both reward models using Eqs.~(\ref{eq:habit_bonus})--(\ref{eq:reward}).
        \STATE Combine scores $R_{s,t,u}^{(i)}=(1-\omega_u)r_{s,t}^{(g,i)}+\omega_u r_{s,t,u}^{(p,i)}$ for each video.
        \STATE Compute $G_{s,u}^{(i)}=\frac{1}{n_s}\sum_{t=1}^{n_s} R_{s,t,u}^{(i)}$.
    \ENDFOR
    \STATE Standardize the $K$ returns and update $\pi_\phi$ using Eq.~(\ref{eq:grpo_loss}).
\UNTIL{convergence}
    \end{algorithmic}
\end{minipage}    
\end{algorithm}

\subsection{Overall Training Process}
\label{sec:overall_training}

We use a two-stage training pipeline consisting of a Supervised Fine-Tuning (SFT) warm-up followed by habit-aware RL post-training. The overall training process is summarized in Algorithm~\ref{alg:HabitSim}.

\subsubsection{Stage 1: Behavioral Alignment via SFT}
We initialize the simulator policy $\pi_\phi$ by supervised fine-tuning on logged user behavior trajectories.
Specifically, given the user's historical behavior $H_{<s}$ and the current session's video sequence $I_s$, the model is trained to autoregressively predict the transformed watch-time sequence  $[C_1, \ldots, C_{n_s}]$:
\begin{equation}
\label{eq:sftloss}
    \mathcal{L}_{SFT} = - \sum_{(H_{<s}, I_s) \in \mathcal{D}} \sum_{t=1}^{n_s} \log \pi_\phi(C_t \mid H_{<s}, I_s, C_{<t}),
\end{equation}
where $\mathcal{D}$ denotes the training dataset.
This stage serves as behavioral cloning with two key roles: (1) it constrains the LLM's output to follow the expected structured format for consumption prediction; and (2) it aligns the video-level predictions with the observed watch-time distribution before habit-aware RL training begins. Together, these provide a stable initialization for the subsequent GRPO stage and reduce cold-start exploration issues.

\subsubsection{Stage 2: GRPO training.}
Building upon the SFT-aligned policy, we proceed to the core optimization phase using the Hybrid Reward-based GRPO framework (Section~\ref{sec:hybrid_grpo}).

Unlike approaches that focus solely on instantaneous responses, this two-stage framework gives the simulator an explicit signal for the cross-session regularities observed in the logs.
By reconciling data noise and user heterogeneity through hybrid reward-based GRPO, HabitSim connects item-level engagement modeling with persistent, habit-consistent session behavior.

\section{Experiments}
\label{sec:experiments}

In this section, we conduct extensive experiments on real-world datasets to evaluate the effectiveness of HabitSim. Specifically, we aim to answer the following three research questions:
\begin{itemize}[leftmargin=*]
    \item \textbf{RQ1 (Overall Performance):} Does HabitSim outperform the compared baselines in modeling held-out watch-time trajectories?
    \item \textbf{RQ2 (Impact of the Session-Level Habit Bonus):} How does the explicit session-level habit-bonus design contribute to the simulator's fidelity?
    \item \textbf{RQ3 (Downstream Application)}: Can HabitSim support model-based policy analysis and downstream recommendation learning?
\end{itemize}

\subsection{Experimental Settings}

\subsubsection{Datasets.} 
\textbf{THU}~\cite{THU}: This dataset comprises large-scale behavioral records collected from a real-world mobile short-video platform. It involves \textbf{ 153561} items and a total of \textbf{1,019,568 interactions} generated by \textbf{10,000 volunteers}, covering a diverse spectrum of user profiles and video categories.
\textbf{KuaiRec}~\cite{gao2022kuairec}: Derived from the Kuaishou online environment, KuaiRec stands out as a nearly \textit{fully-observed} dataset. It involves \textbf{1,411 users} and \textbf{3,327 items}, where almost every user has been exposed to every video. The dataset spans from July 5 to September 5, 2020, and includes rich side information consisting of 45 statistical fields for each item.

\subsubsection{Evaluation.} We evaluate HabitSim using three metrics.

\textbf{Video-level Accuracy.} We calculate the MAE and RMSE between the predicted consumption $\hat{C}_{s,t}$ and the observed consumption target $C_{s,t}$ across all sessions $s$ and steps $t$:
{
\setlength{\abovedisplayskip}{2pt}
\setlength{\belowdisplayskip}{2pt}
\[
    \textstyle
    \text{MAE} = \frac{1}{N}\sum_{s,t}|\hat{C}_{s,t} - C_{s,t}|, \quad 
    \text{RMSE} = \sqrt{\frac{1}{N}\sum_{s,t}(\hat{C}_{s,t} - C_{s,t})^2}.
\]
}

\textbf{Session-level Consistency.} We measure the error in total log-transformed consumption over each session. The training return in Eq.~(\ref{eq:return}) averages reward scores, whereas this evaluation metric sums predicted and observed consumption intensities separately. Let $\Delta_s=\sum_{t=1}^{n_s}(\hat{C}_{s,t}-C_{s,t})$. The two errors are
{
\setlength{\abovedisplayskip}{2pt}
\setlength{\belowdisplayskip}{2pt}
\[
    \textstyle
    \text{MAE} = \frac{1}{|\mathcal{S}|}\sum_{s \in \mathcal{S}} |\Delta_s|, \quad
    \text{RMSE} = \sqrt{\frac{1}{|\mathcal{S}|}\sum_{s \in \mathcal{S}} (\Delta_s)^2}.
\]
}

\textbf{Wasserstein Distance (WD).} We use the Wasserstein Distance ~\cite{villani2009wasserstein} to measure the discrepancy between the real and simulated consumption distributions:
{
\setlength{\abovedisplayskip}{2pt}
\setlength{\belowdisplayskip}{2pt}
\[
    \text{WD} = \inf_{\gamma \in \Gamma(\mathbb{P}(C), \mathbb{P}(\hat{C}))} \mathbb{E}_{(c, \hat{c}) \sim \gamma} [|c - \hat{c}|].
\]}

\subsubsection{Detailed settings.}

We split each dataset chronologically with a ratio of 8:2: for each user, the earliest 80\% of
  sessions form the training set and the most recent 20\% form the test set, so no future session of
  a user is visible during training. A random split over sessions would place a user's later
  sessions in the training set and make the cross-session dependence we study partly recoverable
  from the training data itself.
  HabitSim is implemented with the VeRL framework~\cite{sheng2025hybridflow} on a Linux platform using 4 NVIDIA A100 GPUs.
  We use Qwen-2.5-7B-Instruct~\cite{qwen2025qwen25technicalreport} as the backbone and adopt Low-Rank Adaptation (LoRA)~\cite{hu2022lora} for parameter-efficient tuning.
  The training pipeline contains one SFT epoch followed by one epoch of hybrid reward-based GRPO.
  The denoising model and reward fitting are performed offline before GRPO, and the learned reward is only used during post-training; therefore, HabitSim introduces no additional reward-model
  inference at deployment.
  The personalized reward stores only several scalar coefficients for each user, so its user-specific state is compact.
  During training, we tune the learning rate in $[1 \times 10^{-6}, 1 \times 10^{-5}]$ and the batch size in $[4, 64]$.
  The habit retention coefficient $\lambda$ and the intra-session decay parameter $\delta$ are set to $0.5$ and $0.3$, respectively.

\subsubsection{Baselines.} 

We compare HabitSim with a broad set of baselines spanning conventional watch-time prediction models and recent LLM-based user simulators.

For traditional methods, we include regression and classification paradigms, including Value Regression (\textbf{VR})~\cite{dielman2005least}, Weighted Logistic Regression (\textbf{WLR})~\cite{correa1998statistical}, Ordinal Regression (\textbf{OR})~\cite{winship1984regression}, as well as advanced watch-time prediction frameworks such as TPM~\cite{tpm}, D2Q~\cite{zhan2022deconfounding}, and CREAD~\cite{cread}. These methods primarily focus on fitting watch-time distributions through statistical modeling or multi-stage prediction architectures.

For LLM-based simulators, \textbf{RecAgent}~\cite{recagent} constructs memory-augmented agents to emulate user behaviors via prompting and reflective memory mechanisms. \textbf{DyTa4Rec}~\cite{Temporal-Aware} further models dynamic user trajectories by incorporating temporal sequential behaviors into LLM-driven recommendation simulation. \textbf{Agent4Rec}~\cite{Generative-Agents-in-Recommendation} employs LLMs as generative recommendation agents via prompt-based interaction simulation, enabling autonomous behavioral generation in recommendation environments. \textbf{UserMirrorer}~\cite{Mirror} aligns simulated users with real user preferences through SFT and Direct Preference Optimization (DPO)~\cite{rafailov2023direct}, improving behavioral fidelity from the perspective of preference alignment. In addition, \textbf{Base model} directly performs inference using the backbone LLM without task-specific adaptation, while \textbf{SFT} further fine-tunes the backbone model on user interaction trajectories.

For comparability, all methods are evaluated on the same chronological split and against the same transformed watch-time targets. The LLM-based baselines are treated as trajectory generators under this watch-time evaluation protocol.

\subsection{Preliminary Analysis}\label{sec:motivation_exp}
In this section, we examine the cross-session persistence and user-level heterogeneity that motivate the habit-stock formulation in Figure~\ref{fig:Figure1}. All subsequent analyses are conducted using the THU dataset to maintain a consistent experimental setting.

\subsubsection{Cross-session persistence.}

First, we use the denoised proxy $\tilde{y}_{s,t}$ from Section~\ref{sec:denoise} to conduct a descriptive analysis of inter-session engagement persistence. Session-level engagement is summarized by the mean proxy aggregated over the time steps $t$ within each session $s$.

\begin{figure}[t]
  \centering
  \includegraphics[width=1\linewidth]{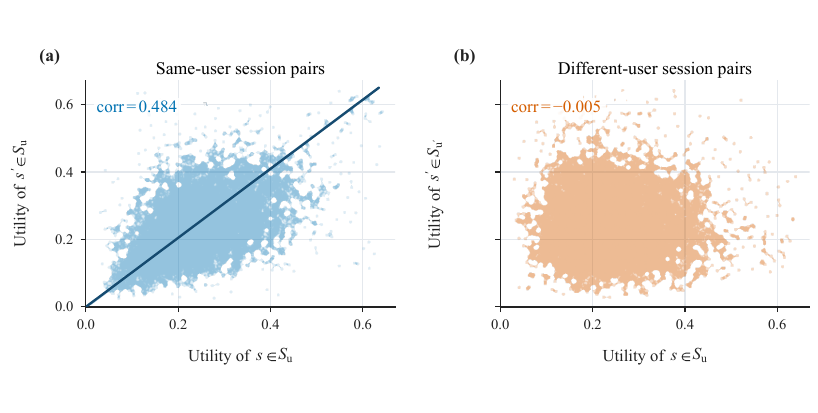}
  \Description{Two scatter plots with the original utility labels: the horizontal axis is Utility of $s \in S_u$, while the vertical axes are Utility of $s' \in S_u$ and Utility of $s' \in S_{u'}$. Panel (a), same-user session pairs, shows a dense cloud elongated along a fitted diagonal line with correlation 0.484; panel (b), different-user session pairs, shows a round cloud with correlation -0.005.}
  \caption{Figure (a) illustrates the association between the engagement proxies of two sessions of the same user, whereas Figure (b) depicts the corresponding association across users.}
  \label{fig:habit_scatter}
  \vspace{0.2cm}
  \end{figure}

Figure~\ref{fig:habit_scatter}(a) illustrates the intra-user session similarity, where each data point represents a pair of randomly sampled sessions from the same individual. The x and y axes denote the corresponding session-level proxy values for sessions $s$ and $s'$, respectively. In contrast, Figure~\ref{fig:habit_scatter}(b) depicts inter-user variability by comparing sessions across different individuals, where the axes represent the proxy values for session $s_u$ of user $u$ and session $s_{u'}$ of user $u'$. Each point in both sub-figures corresponds to a single sampling instance.

As illustrated in Figure~\ref{fig:habit_scatter}(a), we observe a substantial positive correlation (Pearson's $\rho = 0.484$) between distinct sessions belonging to the same user. Conversely, Figure~\ref{fig:habit_scatter}(b) shows negligible correlation across different users (Pearson's $\rho = -0.005$). This sharp contrast confirms that session-level consumption intensity exhibits strong user-specific persistence across time, motivating an explicit cross-session habit state in simulator training.

\subsubsection{Heterogeneity in cross-session persistence}

\begin{figure}[t]
  \includegraphics[width=1\linewidth]{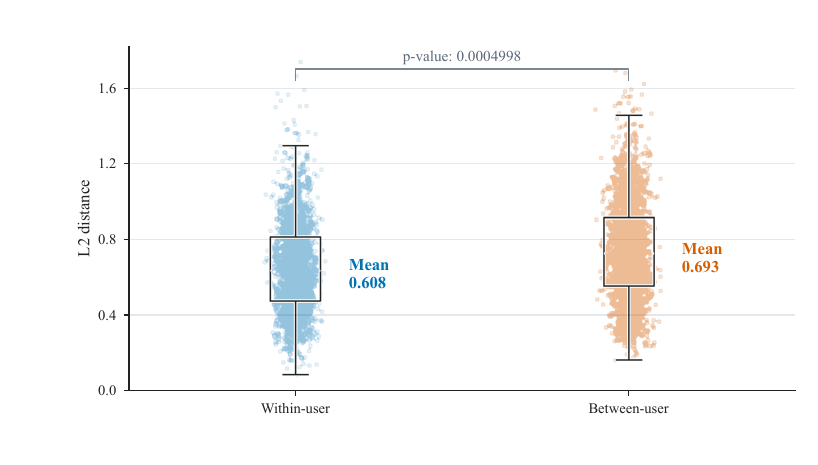}
  \Description{Two box plots with overlaid jittered points showing $L_2$ distance on a vertical axis from 0.0 to about 1.8. The left, blue group is labelled within-user with an annotated mean of 0.608; the right, vermillion group is labelled between-user with an annotated mean of 0.693 and a visibly higher box. The p-value 0.0004998 is annotated at the top.}
  \caption{Visualization of heterogeneous cross-session regularity. The blue group quantifies the $L_2$ divergence between engagement-proxy distributions of video consumption across different sessions of the same user, while the vermillion group measures the divergence between sessions of different users.}
  \label{fig:habit_dist}
\end{figure}

We next investigate heterogeneity in cross-session persistence. Figure~\ref{fig:habit_dist} illustrates the $L_2$ divergence between engagement-proxy distributions of video consumption across distinct sessions. Here, the $L_2$ divergence quantifies behavioral variability: a lower value indicates stronger within-user regularity across sessions, whereas a higher value reflects greater fluctuation.

The mean $L_2$ divergence for within-user session pairs ($\mu = 0.608$) is significantly lower than that for between-user pairs ($\mu = 0.693$, $p < 0.001$), while simultaneously spanning a wide dispersion across individuals. Together, these observations highlight pronounced user-level heterogeneity in cross-session regularity and motivate interpolating between global and personalized reward estimates.

\subsection{Main Experimental Results (RQ1)}

\begin{table}[t!]
  \centering
  \setlength{\tabcolsep}{4pt}
  \caption{The overall performance comparison between our simulator \textbf{HabitSim} and other baselines on both THU and KuaiRec datasets. The best results are highlighted in \textbf{bold} numbers, and the second-best results are \underline{underlined}.}
  \label{tab:main_exp}
  \resizebox{\linewidth}{!}{%
  \begin{tabular}{lcccccccccc}
  \toprule
  \multirow{3}{*}{Method} &
  \multicolumn{5}{c}{THU Dataset} &
  \multicolumn{5}{c}{KuaiRec Dataset} \\
  \cmidrule(lr){2-6} \cmidrule(lr){7-11}
  &
  \multicolumn{2}{c}{Video-level} &
  \multicolumn{2}{c}{Session-level} &
  \multicolumn{1}{c}{Distribution} &
  \multicolumn{2}{c}{Video-level} &
  \multicolumn{2}{c}{Session-level} &
  \multicolumn{1}{c}{Distribution} \\
  \cmidrule(lr){2-3} \cmidrule(lr){4-5} \cmidrule(lr){6-6} \cmidrule(lr){7-8} \cmidrule(lr){9-10} \cmidrule(lr){11-11}
  & MAE & RMSE & MAE & RMSE & WD & MAE & RMSE & MAE & RMSE & WD \\
  \midrule
  \multicolumn{11}{l}{\textit{\textbf{Traditional methods}}} \\
  \hline
  TPM          & 0.9942 & 1.0527 & 3.0574 & 8.0371 & 0.5528 & 0.7221 & 1.8412 & 4.1342 & 6.1032 & 0.3543 \\
  CREAD        & 0.9078 & 1.0735 & 3.4532 & 7.1764 & 0.5136 & 0.6012 & 1.2576 & 5.1021 & 9.2582 & 0.3564 \\
  VR           & 1.0753 & 1.2946 & 3.4661 & 7.0439 & 0.5427 & 0.8137 & 1.7323 & 4.8273 & 7.1823 & 0.4121 \\
  WLR          & 1.0734 & 1.2958 & 3.7085 & 7.3913 & 0.5114 & 0.9823 & 3.2312 & 4.7123 & 8.9561 & 0.3892 \\
  OR           & 1.1654 & 1.4082 & 3.4729 & 7.5785 & 0.5281 & 0.9012 & 3.6231 & 6.1735 & 11.5836 & 0.3872 \\
  D2Q          & 1.1856 & 1.4301 & 3.4937 & 7.6862 & 0.5435 & 0.7268 & 1.9772 & 3.1789 & 5.9321 & 0.4976 \\
  \midrule
  \multicolumn{11}{l}{\textit{\textbf{LLM-based simulators}}} \\
  \hline
  RecAgent     & 0.7444 & 0.9301 & 2.6803 & 4.3039 & \underline{0.2944} & 0.4462 & 0.6157 & 3.4733 & 6.4827 & 0.2613 \\
  DyTa4Rec     & 0.7836 & 0.9583 & 4.3759 & 6.4467 & 0.6031 & 0.5664 & 0.7298 & 6.7514 & 7.0167 & 0.5156 \\
  Agent4Rec    & 0.7231 & 1.0128 & 3.8993 & 6.6537 & 0.4692 & 0.4312 & 0.6073 & 2.5831 & 5.9213 & 0.2643 \\
  UserMirrorer & 0.6793 & 0.9184 & 3.6998 & 6.3331 & 0.4864 & 0.3065 & 0.4607 & 3.7951 & 5.9842 & 0.1925 \\
  Base model   & 0.7469 & 0.9148 & 3.5046 & 5.3619 & 0.4681 & 0.3618 & 0.5073 & 3.9835 & 6.0994 & 0.1706 \\
  SFT          & \underline{0.6437} & \underline{0.7912} & \underline{2.6475} & \underline{4.1163} & 0.3847 & \underline{0.2129} & \underline{0.3186} & \underline{1.8662} & \underline{3.5078} & \underline{0.1083} \\
  \midrule
  \textbf{HabitSim (Ours)} & \textbf{0.6085} & \textbf{0.7599} & \textbf{1.7571} & \textbf{2.7135} & \textbf{0.1714} & \textbf{0.1972} & \textbf{0.2953} & \textbf{1.6548} & \textbf{3.0629} & \textbf{0.0951} \\
  \bottomrule
  \end{tabular}%
  }
\end{table}

Table~\ref{tab:main_exp} reports the overall performance of HabitSim and all baseline methods on the THU and KuaiRec datasets across video-level accuracy, session-level consistency, and distributional Wasserstein Distance (WD).

First, HabitSim substantially outperforms traditional watch-time prediction models (VR, WLR, OR, TPM, D2Q, and CREAD) on every metric across both datasets. Traditional predictors estimate point-wise watch-time distributions from tabular interaction features in isolation, which limits their ability to maintain sequential coherence when rolled out across an entire session, resulting in large cumulative session errors and distributional divergence.

Second, HabitSim consistently surpasses all LLM-based baselines. Prompt-based agents (RecAgent and Agent4Rec) rely on zero-shot reasoning without domain parameter adaptation, yielding considerably higher video-level and session-level errors than fine-tuned models. Among post-trained approaches (DyTa4Rec, UserMirrorer, and SFT), SFT provides a strong video-level behavioral initialization, yet still exhibits noticeable session-level drift (e.g., session MAE of 2.6475 vs.\ 1.7571 and WD of 0.3847 vs.\ 0.1714 on THU). Incorporating habit-aware GRPO post-training enables HabitSim to align complete session rollouts with each user's longitudinal consumption baseline, achieving the best results on both step-wise and trajectory-level metrics.

\subsection{Experimental Analysis (RQ2)}

In this section, we conduct ablation and sensitivity analyses on the THU dataset to evaluate the contribution of each core component in HabitSim.

\begin{table}[t]
    \centering
    \small
    \setlength{\tabcolsep}{8pt}   
    \caption{Ablation study of key components of HabitSim on the THU dataset.}
    \label{tab:ablation_study}
    \begin{tabular}{lcccc}
        \toprule
        \multirow{2}{*}{\textbf{Method}} & \multicolumn{2}{c}{\textbf{Session-level}} & \multicolumn{2}{c}{\textbf{Video-level}} \\
        \cmidrule(lr){2-3} \cmidrule(lr){4-5}
         & MAE & RMSE & MAE & RMSE \\
        \midrule
        w/o Habit & 2.2847 & 3.3162 & 0.6925 & 0.8753 \\
        w/o GRPO & 2.6475 & 4.1163 & 0.6437 & 0.7912 \\
        w/o SFT & 1.8690 & 4.1154 & 0.6770 & 0.7971 \\
        w/o Denoising & 1.9770 & 4.0353 & 0.6832 & 0.8294 \\
        w/o Hybrid Reward & 2.3811 & 4.6018 & 0.7135 & 0.9773 \\
        \textbf{HabitSim (full)} & \textbf{1.7571} & \textbf{2.7135} & \textbf{0.6085} & \textbf{0.7599} \\
        \bottomrule
    \end{tabular}
\end{table}

\subsubsection{Ablation study.}

We compare the full HabitSim framework against five ablated variants in Table~\ref{tab:ablation_study}: removing the cross-session habit bonus (\texttt{w/o Habit}), removing the RL optimization stage (\texttt{w/o GRPO}), removing the supervised warm-up stage (\texttt{w/o SFT}), fitting the reward directly on raw feedback $y_{s,t}$ (\texttt{w/o Denoising}), and replacing the reliability-weighted combination with an unblended reward (\texttt{w/o Hybrid Reward}).

First, comparing the training stages highlights the complementary roles of SFT and GRPO. Removing GRPO (\texttt{w/o GRPO}) retains competitive video-level MAE (0.6437) through token-level behavioral cloning, but incurs the worst session-level MAE (2.6475), confirming that teacher-forced supervision alone suffers from cumulative drift across multi-video sessions. Conversely, removing SFT (\texttt{w/o SFT}) degrades both video-level accuracy and session-level RMSE, showing that SFT provides an essential initialization prior to RL exploration.

Second, every reward-modeling component contributes substantially to trajectory fidelity. Removing the cross-session habit bonus (\texttt{w/o Habit}) increases session-level MAE from 1.7571 to 2.2847, validating the benefit of explicitly rewarding cross-session consistency. Fitting utility parameters without feedback smoothing (\texttt{w/o Denoising}) sharply increases session RMSE (4.0353 vs.\ 2.7135), indicating that incidental noise in raw clicks and completion ratios destabilizes least-squares reward estimation. Finally, removing reliability-weighted personalization (\texttt{w/o Hybrid Reward}) causes the largest degradation in session RMSE (4.6018) and video MAE (0.7135), demonstrating the importance of adaptive shrinkage across heterogeneous users.

\subsubsection{Ablation study of the history-retention coefficient $\lambda$.}

\begin{figure}
    \centering
    \includegraphics[width=0.9\linewidth]{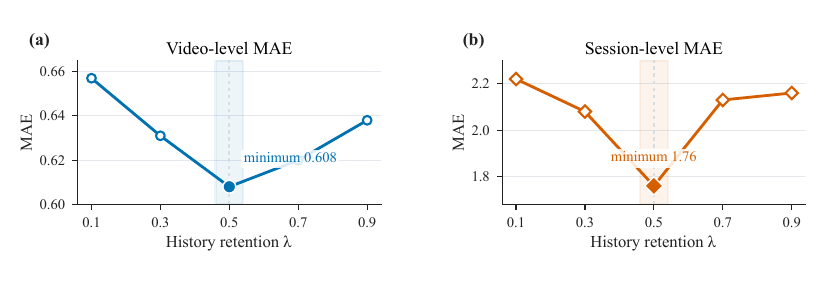}
    \Description{Two aligned line panels with $\lambda$ on the horizontal axis taking the values 0.1, 0.3, 0.5, 0.7 and 0.9. The video-level MAE panel uses blue circular markers and the session-level MAE panel uses vermillion diamond markers; both curves are U-shaped with their minimum at $\lambda=0.5$ (0.608 and 1.76, respectively).}
    \caption{Ablation study of the history-retention coefficient $\lambda$.}
    \label{fig:ablation_lambda}
\end{figure}

To examine the sensitivity of HabitSim to the memory timescale of the habit stock in Eq.~(\ref{eq:hs}), we vary the retention coefficient $\lambda$ from 0.1 to 0.9 in increments of 0.2 and report video-level and session-level MAE in Figure~\ref{fig:ablation_lambda}.

Both metrics follow a consistent U-shaped curve that reaches its minimum at $\lambda=0.5$.

This pattern reflects the balance between recent adaptation and long-term accumulation: a small $\lambda$ over-weights the single most recent session and makes $H_s$ susceptible to transient fluctuations, whereas an overly large $\lambda$ renders the habit stock sluggish to genuine shifts in viewing intensity. An intermediate retention rate ($\lambda=0.5$) effectively integrates multi-session history while remaining responsive to recent engagement trends.

\begin{table}[t]
  \centering
  \small
  \setlength{\tabcolsep}{7pt}
  \caption{Session-level performance comparison with different LLMs. The best results are highlighted in bold.}
  \label{tab:different_basemodel}
  \begin{tabular}{lcccccc}
    \toprule
    \multirow{2}{*}{\textbf{Method}} & \multicolumn{2}{c}{\textbf{Qwen2.5-7B}} & \multicolumn{2}{c}{\textbf{Falcon3-7B}} & \multicolumn{2}{c}{\textbf{Llama-3.1 8B}} \\
    \cmidrule(lr){2-3} \cmidrule(lr){4-5} \cmidrule(lr){6-7}
     & MAE & RMSE & MAE & RMSE & MAE & RMSE \\
    \midrule
    Base model & 3.5046 & 5.3619 & 4.1427 & 8.2975 & 7.2613 & 10.6013 \\
    SFT & 2.6475 & 4.1163 & 2.9844 & 4.3881 & 3.3711 & 4.7629 \\
    \textbf{HabitSim (Ours)} & \textbf{1.7571} & \textbf{2.7135} & \textbf{2.0899} & \textbf{3.3724} & \textbf{2.4795} & \textbf{3.6930} \\
    \bottomrule
  \end{tabular}
\end{table}

\subsubsection{Ablation study for base model}

To assess generalizability across different foundation models, we instantiate our training pipeline on Falcon3-7B~\cite{almazrouei2023falcon} and Llama-3.1-8B~\cite{dubey2024llama3} alongside Qwen2.5-7B, comparing zero-shot base inference, SFT, and HabitSim in Table~\ref{tab:different_basemodel}.

Across all three model families, SFT substantially reduces the large initial errors of the unadapted base models, and HabitSim consistently delivers a further substantial reduction in both session-level MAE and RMSE (e.g., reducing session MAE by 33.6\% on Qwen2.5-7B, 30.0\% on Falcon3-7B, and 26.4\% on Llama-3.1-8B relative to SFT). This consistent improvement confirms that habit-aware GRPO post-training is model-agnostic and transfers effectively across diverse LLM architectures.

\subsection{Simulated Experiments (RQ3)}
In this section, we demonstrate HabitSim's utility for downstream recommendation research through two simulation studies: (1) an offline strategy analysis examining how diversity-aware reranking alters category-level consumption regularity, and (2) a cold-start policy optimization study leveraging HabitSim-generated trajectories for data augmentation. All users and interactions evaluated here are strictly disjoint from the logs used to train HabitSim.

\subsubsection{Diversity-aware strategy analysis}
A primary use case of user simulators is evaluating how candidate recommendation strategies reshape longitudinal engagement patterns prior to online deployment.
Using HabitSim to roll out continuous watch-time trajectories, we compare the baseline recommendation feed against diversity-aware reranking via Maximal Marginal Relevance (MMR)~\cite{MMR}, which promotes broader category coverage within each viewing session.

\begin{figure}[t]
  \centering
  \includegraphics[width=0.94\linewidth]{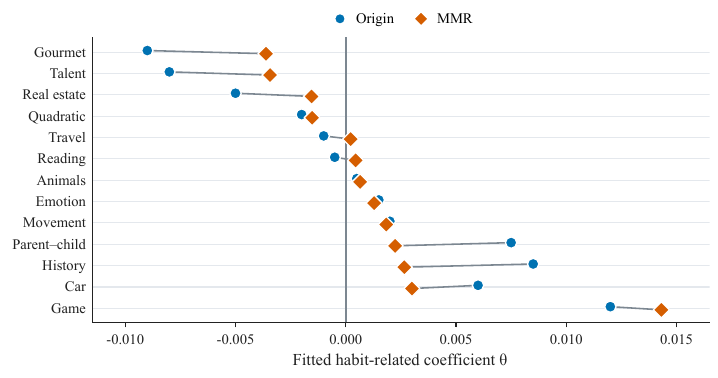}
  \caption{Fitted habit-reference coefficients $\theta$ under the original feed and MMR reranking. For \textit{Car}, the coefficient decreases from $0.006$ to $0.003$.}
  \Description{A paired dot plot compares 13 categories. Blue circles show the original feed and orange diamonds show MMR. The MMR point lies closer to zero in 11 categories, including Car, where the coefficient halves from 0.006 to 0.003. Only Game and Animals move farther from zero.}
  \label{fig:category_theta}
\end{figure}

Figure~\ref{fig:category_theta} compares the fitted habit-reference coefficient $\theta$ under the original feed (\textit{Origin}) and after MMR reranking for 13 video categories.
In 11 categories, $\theta$ moves closer to zero under MMR. For example, the positive coefficient for \textit{Car} falls from $0.006$ to $0.003$, while the negative coefficients for \textit{Gourmet} and \textit{Talent} become less negative.
In the other two categories, \textit{Game} and \textit{Animals}, the positive coefficients increase.
These changes describe how the fitted reference level $\theta H_s$ varies with the feed for a given history. The interaction between past and current consumption also depends on $\eta$ through $2\eta\theta$ (Section~\ref{subsec:habit}), so $\theta$ alone cannot establish how strongly past consumption influences the simulated reward.

\subsubsection{Policy optimization}
  On the other hand, simulators can also be used to improve downstream recommendation policies, especially for cold-start users with limited interaction histories. To simulate this data-scarce setting, we retain only a small portion of each user's real training interactions, termed the \textit{retained ratio}, and
  investigate whether HabitSim-generated synthetic interactions can serve as useful data augmentation for policy learning. For example, a 5\% retained ratio means that only 5\% of each user's real training interactions are used for training, indicating a more severe cold-start setting.
  
  We formulate the downstream recommendation task as a completion-oriented ranking problem, since completion rate is a key optimization objective in short-video recommendation systems. For each user, videos with completion rates in the top 30\% are treated as positive samples, while videos in the bottom 30\% are
  treated as negative samples. We then construct pairwise ranking instances by pairing positive and negative videos from the same user. For HabitSim-generated interactions, we use the predicted watch time from HabitSim to estimate the completion rate, and apply the same selection rule to construct
  synthetic positive and negative samples.

  We compare three training strategies. \textbf{(1) Real:} trains the recommendation model using only the retained real interactions. \textbf{(2) Rule-Aug:} uses the same synthetic candidates as HabitSim-Aug, but labels them with a metadata-profile rule built only from the retained real history. It estimates each user's
  smoothed completion preference over category, tag, author, item hierarchy, and duration, then treats the top- and bottom-scored candidates as pseudo-positive and pseudo-negative samples. \textbf{(3) HabitSim-Aug:} uses HabitSim-predicted completion rates to label synthetic interactions, and
  combines these synthetic pairs with real pairs for training. For augmented methods, the synthetic-to-real training pair ratio is fixed to 0.50, i.e., one synthetic pair is added for every two real training pairs.

  We instantiate the recommendation policy with three ranking models, NFM~\cite{NFM}, DeepFM~\cite{DeepFM}, and WideDeep~\cite{Cheng2016WideDeep}. The input features include user profiles, item attributes, user-item categorical identifiers, and numerical item-side features. All models are optimized with the Bayesian Personalized Ranking (BPR) loss, which encourages
  the predicted score of a positive item to be higher than that of a negative item for the same user. During evaluation, we use reserved real interactions that are not used for training, and report AUC and NDCG@10 under the same completion-oriented criterion.

  The results are shown in Table~\ref{tab:policy_optimization}. HabitSim-Aug consistently achieves the best AUC and NDCG@10 across the ranking models and retained ratios in this offline evaluation. Compared with Real, the augmentation introduces additional completion-oriented supervision, and its advantage over Rule-Aug indicates that the generated responses contain useful signals beyond the metadata-profile rule under the specified protocol. Rule-Aug mainly helps under severe data scarcity (5\% retained ratio), while its benefit diminishes at 10\% and 20\% retained ratios.

\begin{table}[t]
  \centering
  \small
  \setlength{\tabcolsep}{3pt}

  \caption{Policy optimization results under simulated cold-start settings.}
  \label{tab:policy_optimization}

  \begin{tabular}{llcccccc}
  \toprule

  \multirow{2}{*}{Model} &
  \multirow{2}{*}{Data} &
  \multicolumn{2}{c}{5\%} &
  \multicolumn{2}{c}{10\%} &
  \multicolumn{2}{c}{20\%} \\

  \cmidrule(lr){3-4}
  \cmidrule(lr){5-6}
  \cmidrule(lr){7-8}

  & & AUC & NDCG & AUC & NDCG & AUC & NDCG \\

  \midrule

  \multirow{3}{*}{NFM}
  & Real
  & 0.5380 & 0.6341
  & 0.6474 & 0.7283
  & 0.5881 & 0.6839 \\

  & Rule-Aug
  & 0.6196 & 0.6995
  & 0.6097 & 0.7203
  & 0.5833 & 0.6700 \\

  & HabitSim
  & \textbf{0.7869} & \textbf{0.7689}
  & \textbf{0.7756} & \textbf{0.7686}
  & \textbf{0.7731} & \textbf{0.7672} \\

  \midrule

  \multirow{3}{*}{DeepFM}
  & Real
  & 0.5545 & 0.6435
  & 0.6760 & 0.7265
  & 0.6752 & 0.7134 \\

  & Rule-Aug
  & 0.6025 & 0.6817
  & 0.6631 & 0.7265
  & 0.6600 & 0.7148 \\

  & HabitSim
  & \textbf{0.7534} & \textbf{0.7561}
  & \textbf{0.7683} & \textbf{0.7582}
  & \textbf{0.7669} & \textbf{0.7545} \\

  \midrule

  \multirow{3}{*}{WideDeep}
  & Real
  & 0.5512 & 0.6395
  & 0.6770 & 0.7251
  & 0.6885 & 0.7179 \\

  & Rule-Aug
  & 0.6457 & 0.7273
  & 0.5865 & 0.7086
  & 0.6238 & 0.7103 \\

  & HabitSim
  & \textbf{0.7519} & \textbf{0.7559}
  & \textbf{0.7506} & \textbf{0.7589}
  & \textbf{0.7733} & \textbf{0.7520} \\

  \bottomrule
  \end{tabular}
  \end{table}

\section{Conclusion}

In this work, we presented HabitSim, a habit-aware LLM user simulator for short-video recommendation. Drawing on economic habit-formation theory, HabitSim combines mean per-video gratification with a quadratic penalty for deviations from a user's historical reference level. To make reward estimation robust on real-world logs, we introduced a multi-task denoising module to extract low-variance engagement targets from raw implicit feedback, and designed a hybrid reward that weights population and personalized scores according to held-out fit and user history length. Optimizing session trajectories via GRPO from an SFT warm-up policy, HabitSim consistently outperforms traditional watch-time predictors and representative LLM simulators on two real-world benchmarks, while providing an effective testbed for offline diversity analysis and cold-start policy augmentation.

Several directions remain promising for future investigation. First, extending the simulation output space beyond continuous watch time to jointly generate discrete multi-behavior actions—such as likes, shares, comments, and session exits—would broaden applicability across interactive recommendation tasks. Second, decomposing the aggregate habit stock into fine-grained category- and time-of-day-aware states could capture multi-routine viewing patterns more expressively. Finally, coupling offline simulator-guided policy iteration with live online A/B experiments offers an important avenue for closing the sim-to-real evaluation loop.

\bibliographystyle{ACM-Reference-Format}
\bibliography{references}

\end{document}